\documentclass[11pt,letterpaper]{article}
\usepackage[margin=0.83in,top=0.78in,bottom=0.8in]{geometry}
\usepackage[T1]{fontenc}
\usepackage{lmodern,microtype,amsmath,amssymb,graphicx,booktabs,tabularx,array,xcolor,caption}
\usepackage[hyphens]{url}
\usepackage[colorlinks=true,linkcolor=blue!45!black,citecolor=blue!45!black,urlcolor=blue!45!black]{hyperref}
\usepackage{fancyhdr,float}
\usepackage{enumitem}
\usepackage{tikz}
\usetikzlibrary{arrows.meta,positioning}
\setlist[itemize]{leftmargin=1.4em,topsep=3pt,itemsep=2pt}
\hypersetup{pdftitle={V2B: Quantized Bimanual Gesture Input for Precision Spatial Editing in Extended Reality},pdfauthor={Doo Yon Kim},pdfsubject={Computational analysis of bimanual spatial input},pdfkeywords={XR, HCI, gesture input, CAD, quantization, reachability}}
\newcommand{\M}{\mathcal{M}}
\newcommand{\T}{\mathcal{T}}
\title{\vspace{-1.9em}\Large\bfseries V2B: Quantized Bimanual Gesture Input for\\[2pt] Precision Spatial Editing in Extended Reality}
\author{Doo Yon Kim}
\date{\small December 2026}
\begin{document}
\maketitle
\thispagestyle{fancy}
\vspace{-1.45em}
\begin{abstract}
A designer editing a virtual model may know the required change in length without knowing how far to move a hand to produce it. V2B separates these decisions. One hand selects a Cartesian axis and the other requests a signed increment. We reconstruct two gesture vocabularies from a 2016 virtual reality prototype and ask how many target changes each can express within a fixed number of commands. We compare 385 sets of one to four magnitudes under three rules for intermediate values. For 20 target changes from 5 to 100 ticks in steps of 5, the original magnitudes of 10, 25 and 50 reach 17 targets in at most three commands when intermediate values are unrestricted, and 15 when they must stay between the start and the target. Under the latter rule, 5, 20 and 50 reach 19 targets. This is the unique best triple among all 19,600 choices of distinct integer magnitudes from 1 to 50. Allowing a five-tick excursion on either side lets a different triple, 5, 30 and 50, reach all 20 targets. These results show how the permissible path of an edit affects the choice of gesture increments. They quantify numerical reachability under correct command recognition. Human performance and tracking accuracy remain open empirical questions.
\end{abstract}

\section{Introduction}
A designer inspecting a steel beam in virtual reality (VR) wants to extend its span by 35~mm while keeping its cross-section fixed. The desired change specifies a parameter, a direction and a length. A hand motion can convey direction, but its amplitude alone leaves the length ambiguous. With signed steps of 20 and 5~mm, the designer can request $+20,-5,+20$~mm. The running changes are 20, 15 and 35~mm. The beam stays within the allowable interval even as one command reverses direction.

Units matter at every interface. An inch is exactly 25.4~mm \cite{nist2006}. A team exchanging inch-based dimensions with a metric model must agree on the unit attached to each number. The Mars Climate Orbiter investigation documented a related mismatch in impulse, where ground software supplied pound-force seconds to a system expecting newton seconds \cite{nasa1999}. The investigation of Air Canada Flight 143 documented a fuel conversion involving pounds and kilograms \cite{gimli1983}. An editor can make a numerical step repeatable while still propagating a unit error.

The V2B prototype, developed at NYU's Interactive Telecommunications Program in 2016 \cite{kim2016,kim2018}, used the left hand to choose an axis and the right hand to adjust a model. The designer simplified six signed adjustments to two following informal feedback. The surviving legends raise a question that can be answered independently of the tracker. \emph{For a given number of commands, which increments let the user reach a specified dimension without violating bounds along the way?}

We reconstruct the two designs, derive an exact test for three-command edits and exhaustively compare candidate mappings. We also examine the cost of switching resolutions and the effect of changing the target set. All computations use an explicit model of accepted commands. The archive establishes the design history, while the new analysis establishes which numbers the model can express.

\section{Background and related work}
\subsection{Scale and precision in immersive editing}
An architect can show a building at tabletop scale in VR or register it against a site in augmented reality (AR) \cite{milgram1994,azuma1997}. \emph{Viewing scale} maps the building into the displayed scene. \emph{Model dimensions} specify lengths in a coordinate frame. \emph{Input resolution} sets the increments a command can request. The same one-millimeter edit is possible in either view, even when physical registration is less precise.

Mine et al.\ studied proprioceptive cues in VR \cite{mine1997}. PRISM varies control gain as movement slows \cite{frees2007}. Other techniques constrain axes on multitouch surfaces \cite{au2012} or map gaze and pinches to continuous object scaling \cite{mheen2026}. Virtual keypads let users enter precise numbers directly \cite{matono2025}. V2B instead encodes a correction as a sequence of signed steps.

\subsection{From a gesture to an engineering parameter}
Computer-aided design (CAD) in VR encompasses immersive modeling \cite{feeman2018}, solid modeling kernels \cite{cad2025} and inference of parametric operations from hand motion \cite{kukreja2026}. V2B assumes that an editable parameter has already been selected. We ask which numerical commands to offer for that parameter.

Following computational approaches to interface design \cite{oulasvirta}, we optimize a measurable property of a mapping. Positive steps resemble the postage stamp problem, in which a limited number of denominations must cover a consecutive range \cite{kohonen}. V2B allows subtraction and can restrict intermediate states. We count all reachable targets, including those beyond the first gap.

\section{The V2B prototype and its design record}
\subsection{From micrometer graduations to finger poses}
\begin{figure}[H]
\centering
\begin{minipage}[t]{0.46\linewidth}
\vspace{0pt}\centering\includegraphics[width=\linewidth]{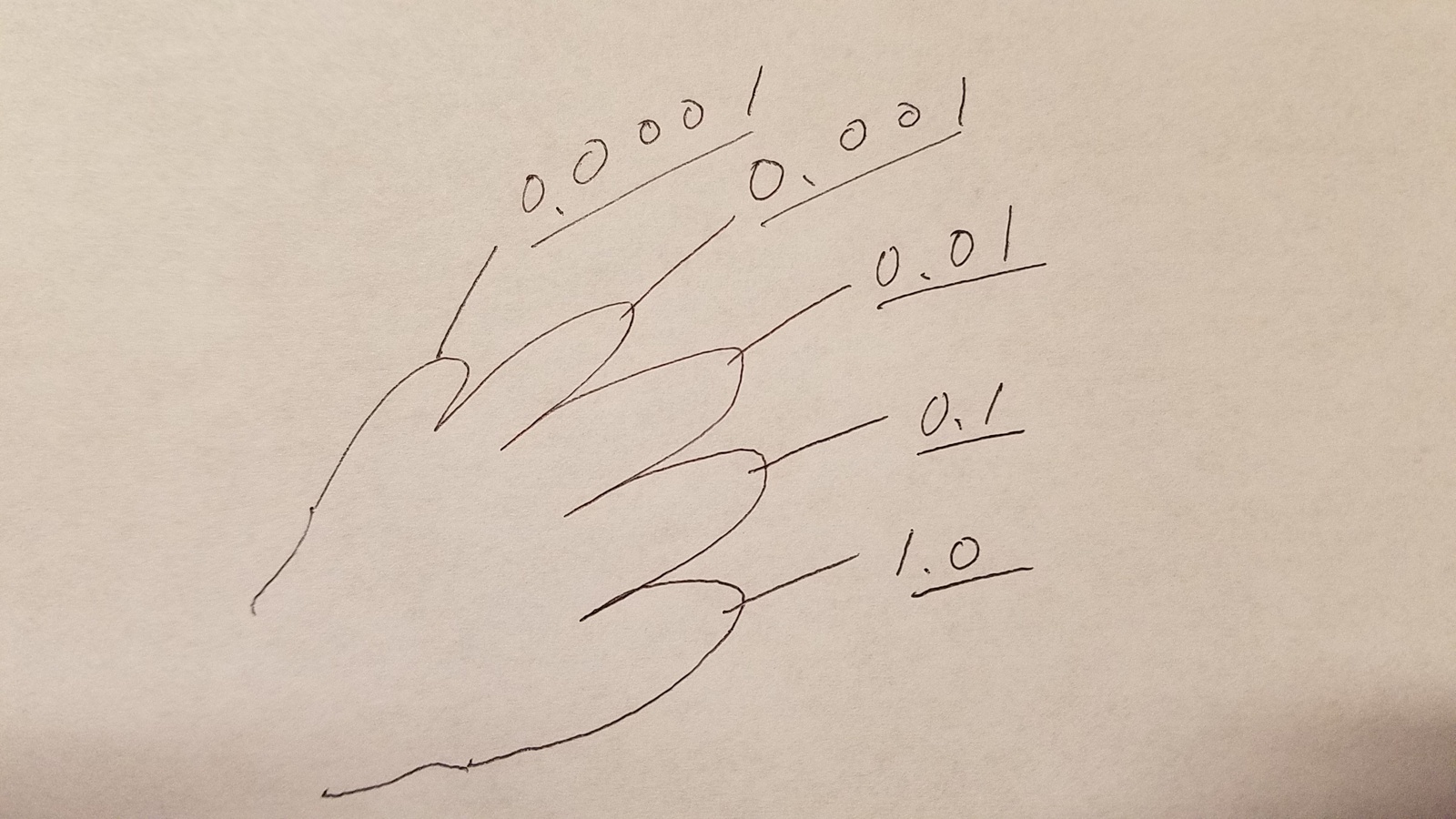}\\[-1pt]
\small (a) Multiresolution hand sketch.
\end{minipage}\hfill
\begin{minipage}[t]{0.51\linewidth}
\vspace{0pt}\centering\includegraphics[width=\linewidth]{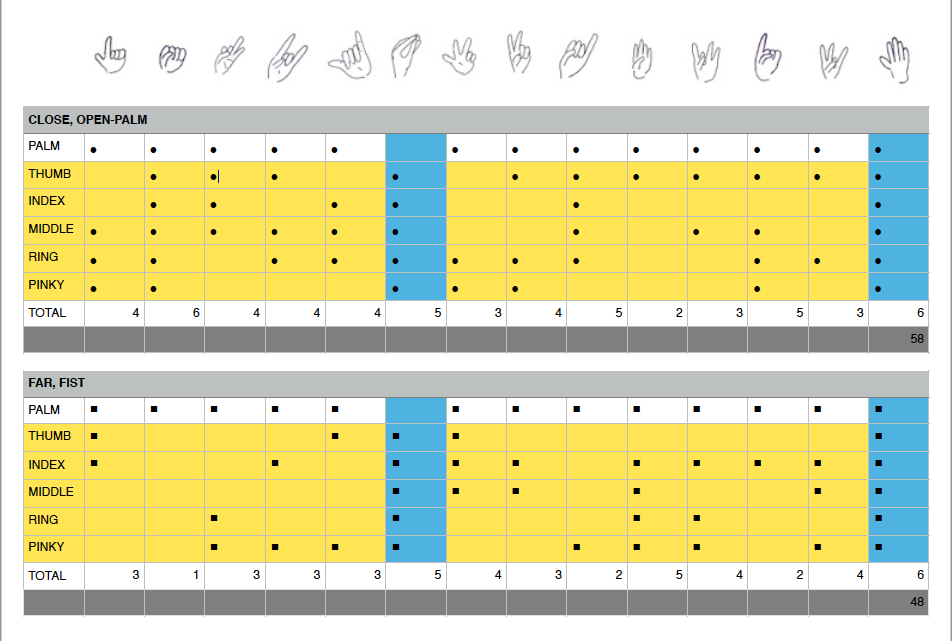}\\[-1pt]
\small (b) Candidate posture/distance chart.
\end{minipage}
\caption{Exploration of step sizes and hand postures in October 2016 \cite{kim2018}. The chart records candidate finger relationships for open-palm and fist starting poses.}
\label{fig:initial}
\end{figure}

A mechanical micrometer's sleeve and thimble inspired the use of multiple scales. An October 2016 sketch assigned five magnitudes to fingers, ranging from 1 to 0.0001. A second drawing considered finger distances under two starting postures (Figure~\ref{fig:initial}). These artifacts record candidate inputs. They supply no calibration between the drawn labels and physical length.

\subsection{How the two hands divide the task}
\begin{figure}[H]
\centering
\includegraphics[width=0.72\linewidth]{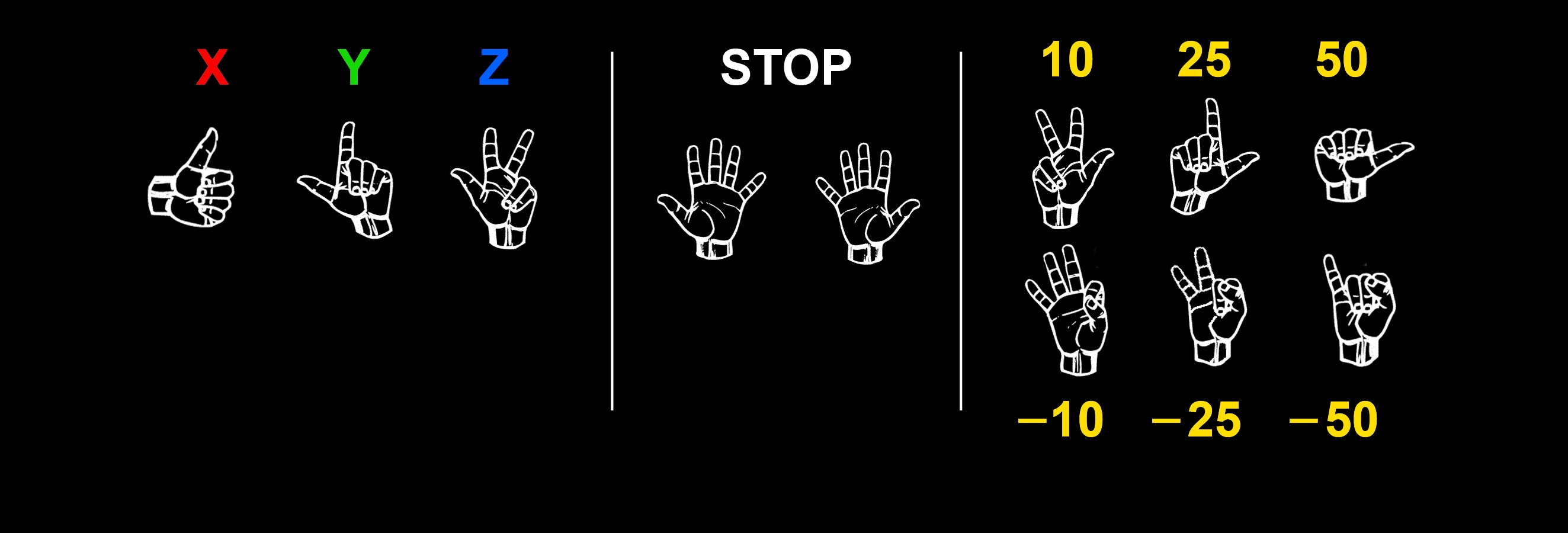}\\[-1pt]
\small (a) Three signed magnitudes (original instruction legend).\\[4pt]
\includegraphics[width=0.72\linewidth]{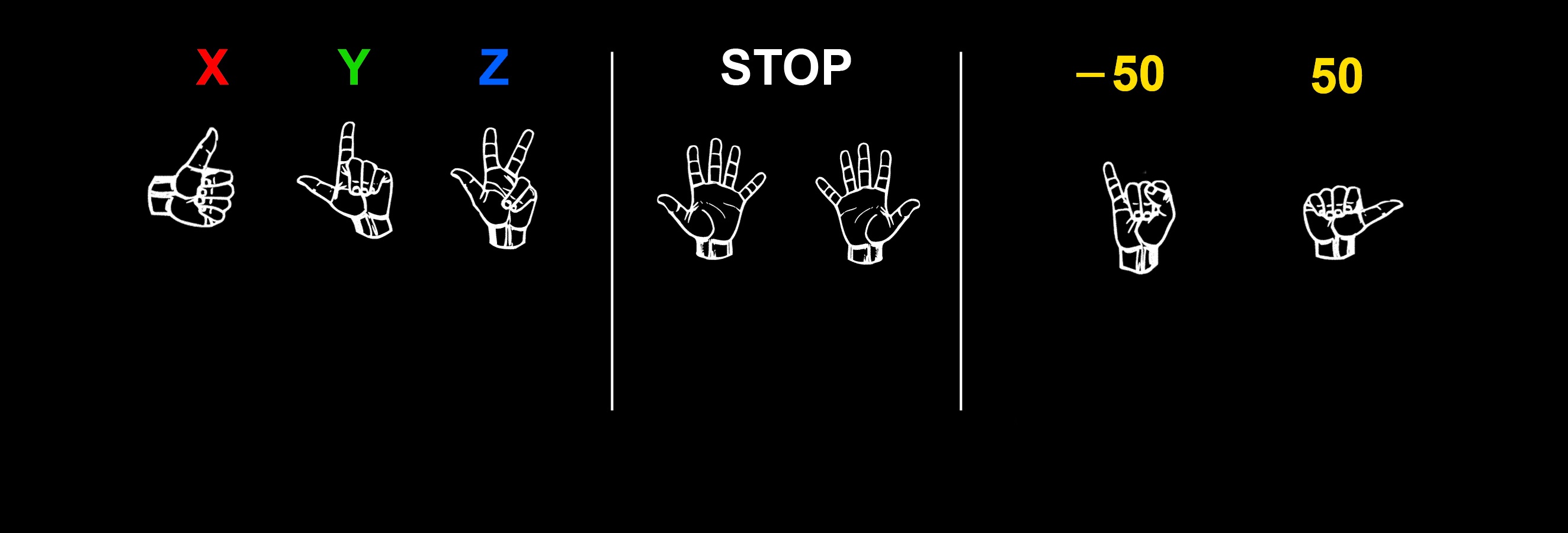}\\[-1pt]
\small (b) Reduced binary increment vocabulary (later legend).
\caption{The two archived legends \cite{kim2018}. Both preserve the axis and stop poses. The right-hand vocabulary shrinks from six signed adjustments to two. The labels have no documented physical unit.}
\label{fig:legend}
\end{figure}

The left hand selects $X$ with the thumb, $Y$ with the thumb and index finger, and $Z$ with the thumb, index and middle fingers. The corresponding red, green and blue feedback makes the selection visible. The three-finger mnemonic evokes orthogonal axes, although the actual poses add fingers cumulatively (Figure~\ref{fig:legend}).

The project record attributes the use of the thumb for increase and little finger for decrease to feedback from architect Marek Walczak \cite{kim2018}. The first published legend offered $\pm10$, $\pm25$ and $\pm50$. After informal demonstrations revealed difficulty with the scale assignments, the designer retained only $\pm50$. The record does not give participant counts or error rates. We therefore use the legends to define two numerical vocabularies and leave their relative learnability open.

\subsection{What the recordings establish}
\begin{figure}[H]
\centering
\begin{minipage}[t]{0.56\linewidth}
\vspace{0pt}\centering\includegraphics[height=1.58in]{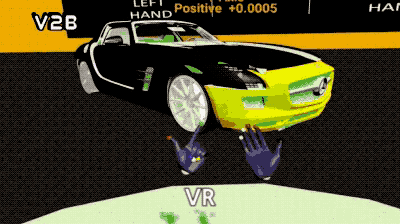}\\
\small (a) Frame from the archived VR animation.
\end{minipage}\hfill
\begin{minipage}[t]{0.42\linewidth}
\vspace{0pt}\centering\includegraphics[height=1.58in]{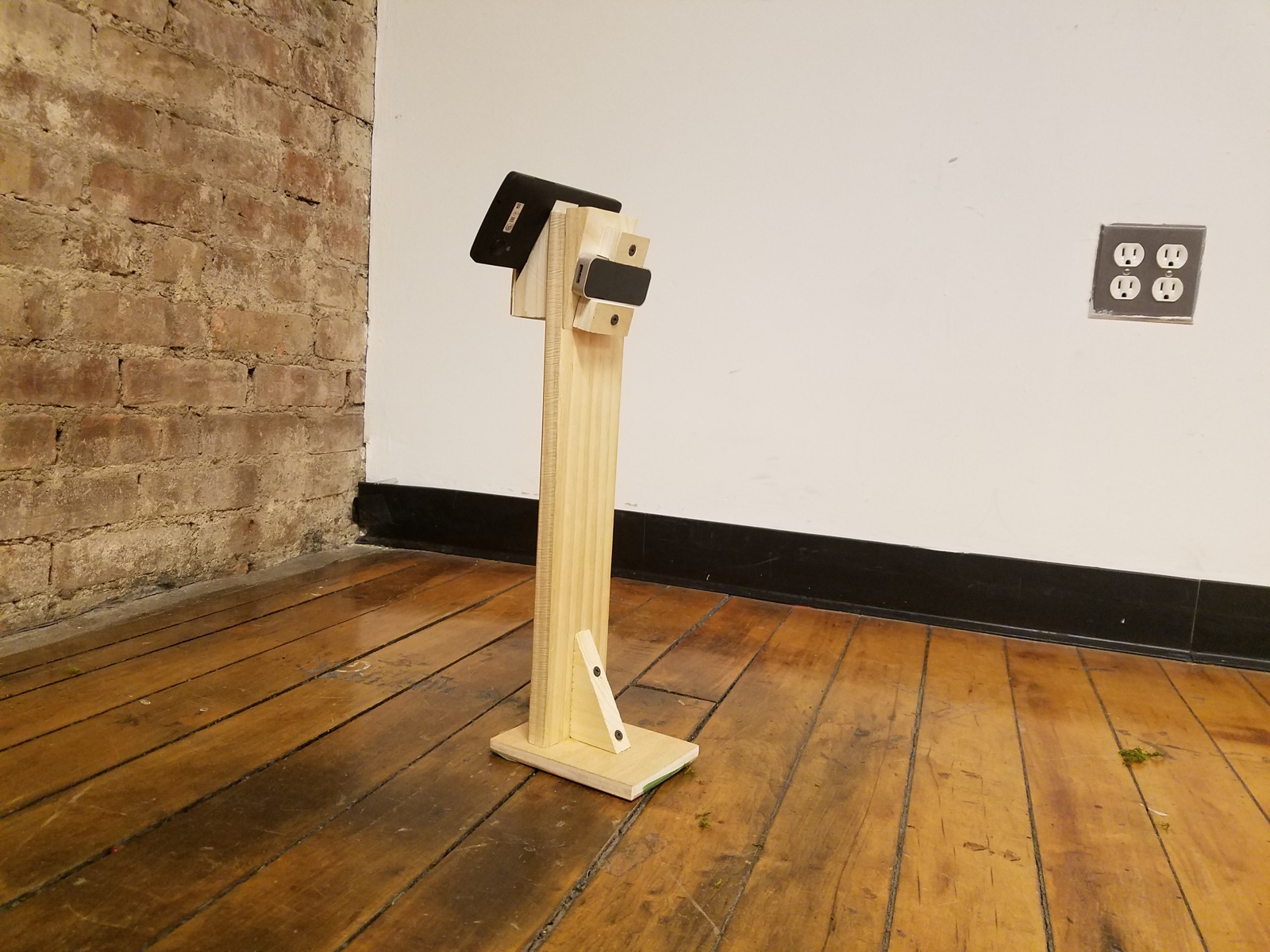}\\
\small (b) Prototype hardware stand.
\end{minipage}
\caption{Archived prototype and apparatus \cite{kim2018}. The vehicle view shows both tracked hands. The stand left the hands free during demonstrations.}
\label{fig:prototype}
\end{figure}

\begin{figure}[H]
\centering
\newcommand{\vidpanel}[2]{\begin{minipage}[t]{0.485\linewidth}\centering\vspace{0pt}\includegraphics[width=\linewidth]{figures/#1}\\[-1pt]\small #2\end{minipage}}
\vidpanel{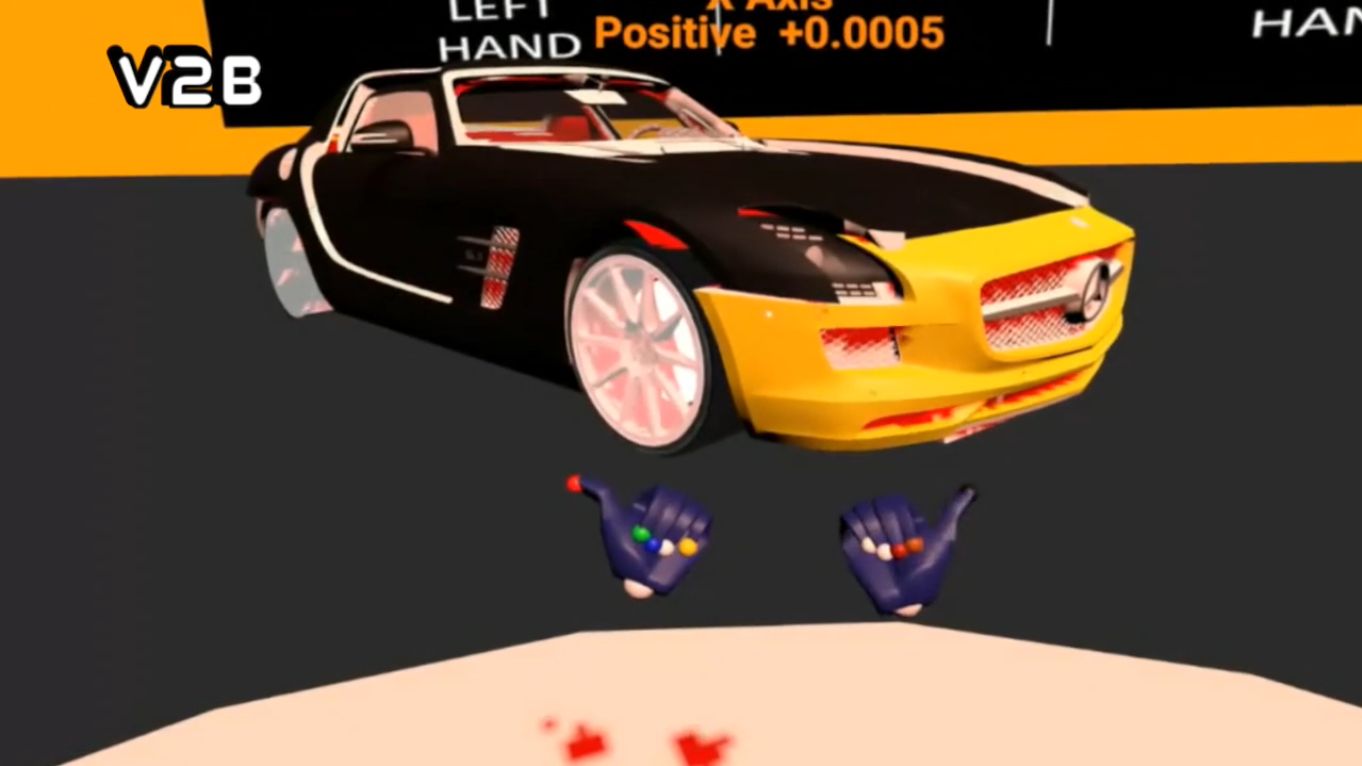}{(a) 00:14 --- $X$ axis, red feedback}\hfill
\vidpanel{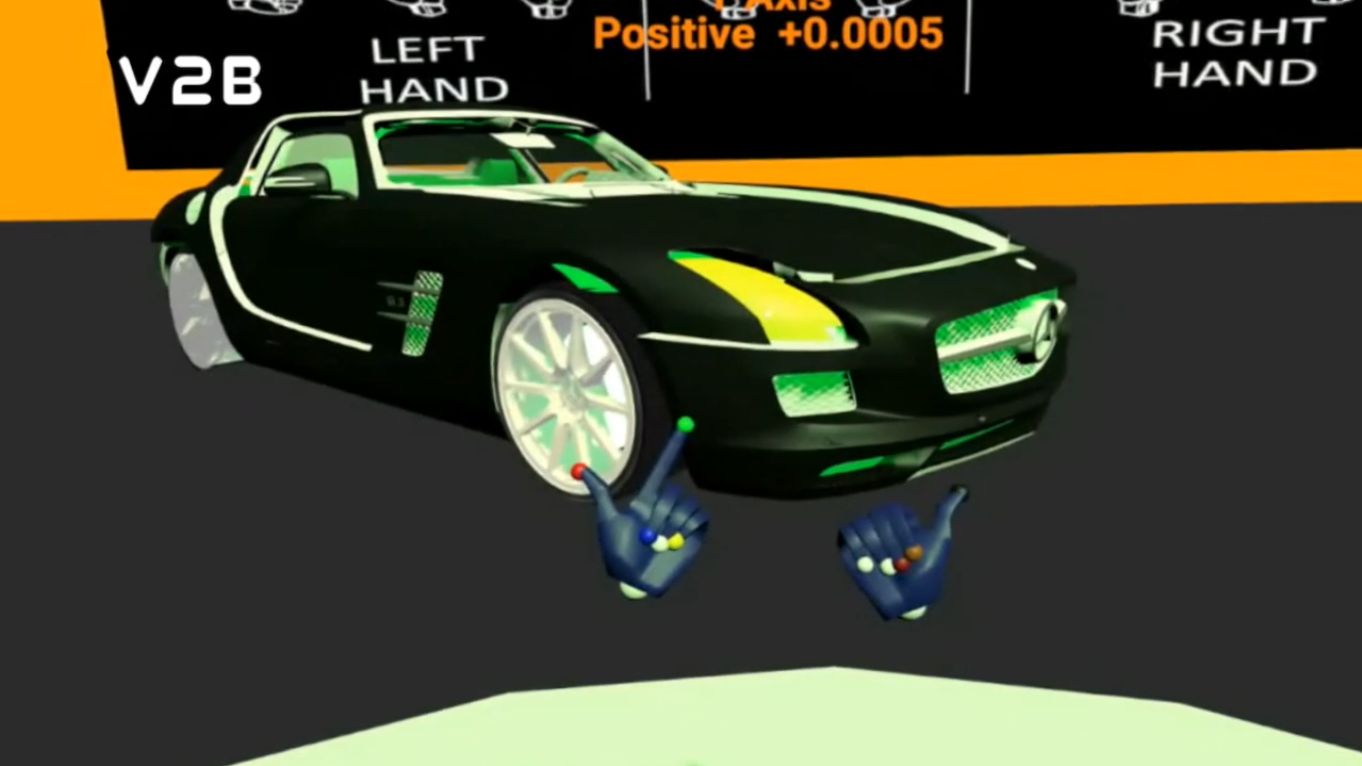}{(b) 00:20 --- $Y$ axis, green feedback}\\[5pt]
\vidpanel{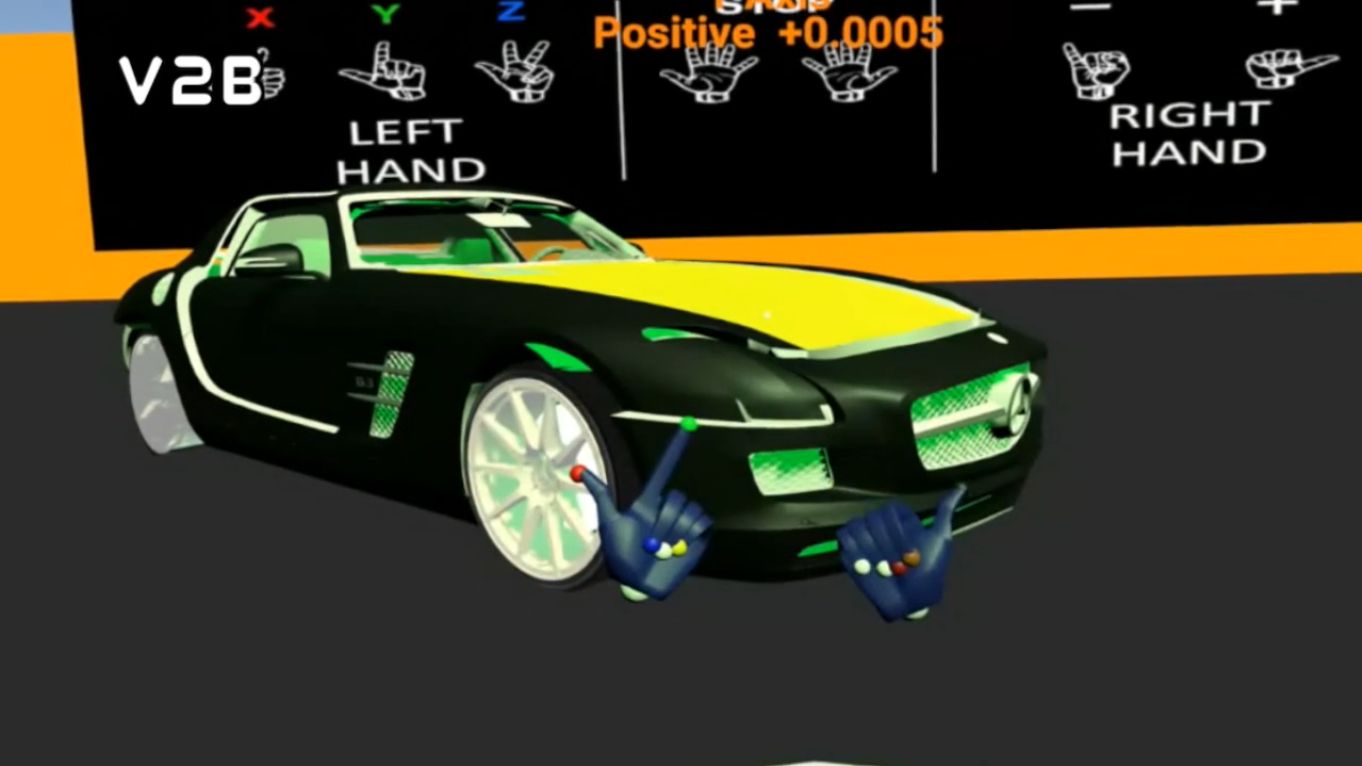}{(c) 00:28 --- $Y$ axis, alternate view}\hfill
\vidpanel{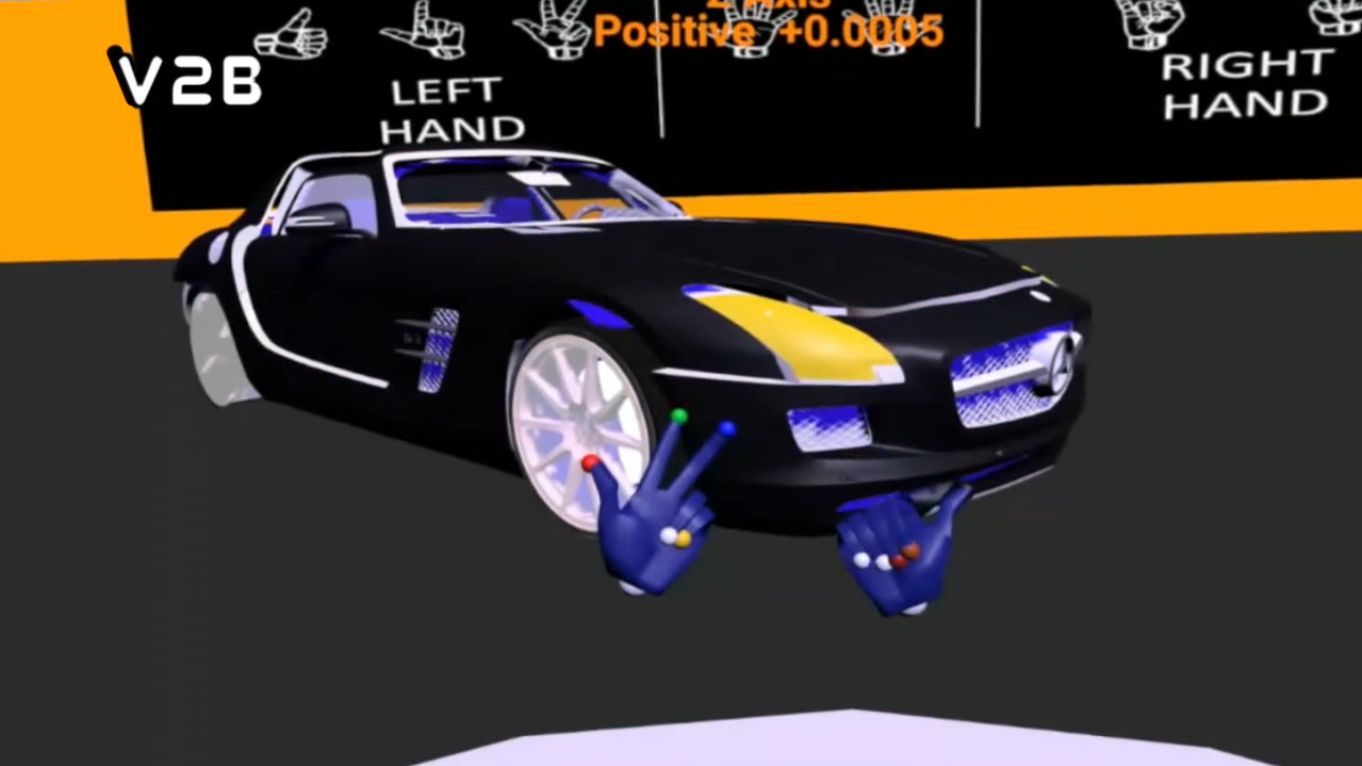}{(d) 00:35 --- $Z$ axis, blue feedback}
\caption{Four frames from the 720p Vimeo demonstration \cite{kimvimeo}. The active axis changes the vehicle color. Two views of $Y$ illustrate the same selection from different viewpoints. Times are approximate.}
\label{fig:video}
\end{figure}

The prototype used an Oculus headset with a Leap Motion optical hand tracker. A wooden stand supported the tracker and a smartphone for recording (Figure~\ref{fig:prototype}). The 2016 project log and YouTube demonstration document the work \cite{kim2016,kimvideo2016}. The separate Vimeo recording shows axis-dependent feedback and a displayed value of $+0.0005$ (Figure~\ref{fig:video}). No available record establishes a conversion between that value and the label 50.

\textbf{Reconstruction rule.} We transcribed the right-hand labels from each legend and used their absolute values as the candidate step sizes. For a new three-magnitude assignment, a designer could retain the six poses in Figure~\ref{fig:legend}a and relabel each sign pair in ascending order. For example, the pair formerly labeled $\pm10$ would issue $\pm5$, the $\pm25$ pair would issue $\pm20$, and $\pm50$ would remain unchanged. This preserves the pose count and lets the numerical effect of remapping be examined separately from recognition.

\section{A model of signed dimensional edits}
\subsection{Command semantics}
The original Unity project and event logs were unavailable. We model one accepted right-hand command as one adjustment, with a release before another adjustment. The model permits any sequence of decoded poses. Holding a pose, finger motion, recognition latency and release time carry no additional modeled cost. The target, editable parameter and coordinate frame are fixed before the sequence begins.

Let $\mathbf d=(d_x,d_y,d_z)^\top$ be three independent lengths in a canonical unit. Let $a$ select an axis, $s\in\{-1,+1\}$ the sign and $m\in\M$ a positive integer magnitude. One tick has length $r$ in display unit $u$, and $c_u$ converts that unit to the canonical one. The proposed update is
\begin{equation}\label{eq:update}
\mathbf d_{j+1}=\mathbf d_j+s_jm_j r c_u\,\mathbf e_a .
\end{equation}
For millimeters as the canonical unit, $c_{\rm in}=25.4$. An increment of $0.1$ inch therefore adds exactly $2.54$~mm. A neutral or stop pose issues no update. An application should reject a unit mismatch or nonpositive length, preview the proposed change, then check the stored parameter after commitment. Coupled constraints in a CAD model may alter dependent dimensions and require a separate check.
\begin{figure}[H]
\centering
\begin{tikzpicture}[font=\small, node distance=0.58cm and 0.42cm, >=Latex,
  box/.style={draw=black!55,rounded corners=2pt,fill=black!3,align=center,minimum height=1.1cm,text width=2.55cm},
  arr/.style={->,thick,draw=black!70}]
\node[box] (axis) {Axis hand\\$X, Y, Z$ / Stop};
\node[box,below=of axis] (step) {Magnitude hand\\$s, m$ / Neutral};
\node[box,right=of axis,yshift=-0.85cm] (decode) {Command decoder\\$(a,s,m,r,u)$};
\node[box,right=of decode] (edit) {Proposed edit\\$\Delta d_a=srmc_u$};
\node[box,right=of edit] (feedback) {Preview + feedback\\axis, unit, value};
\draw[arr] (axis.east) -- ++(0.17,0) |- (decode.west);
\draw[arr] (step.east) -- ++(0.17,0) |- (decode.west);
\draw[arr] (decode) -- (edit);
\draw[arr] (edit) -- (feedback);
\draw[arr] (feedback.south) -- ++(0,-0.65) -| (decode.south);
\end{tikzpicture}
\caption{Proposed transaction for a unit-aware editor. The preview exposes the parameter, axis, unit and value before the application commits the edit.}
\label{fig:model}
\end{figure}
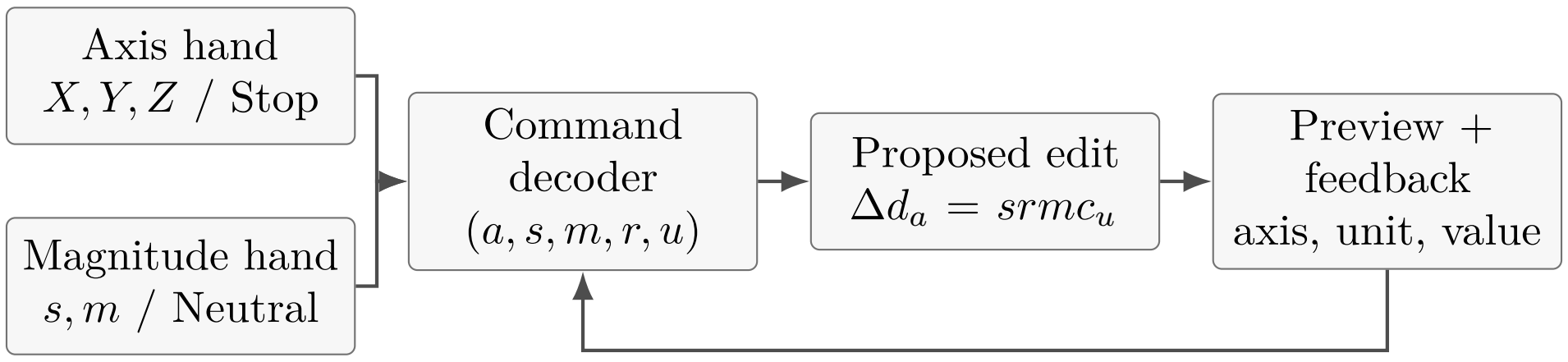
\subsection{Reachability under path constraints}
Measure displacement from the starting dimension in ticks. With fixed axis and resolution, the cumulative displacement after $j$ adjustments is $x_j=\sum_{i=1}^j s_i m_i$ and $x_0=0$. Under unrestricted signed addition, the reachable set with unlimited commands is $\gcd(\M)\mathbb Z$ by B\'ezout's identity. The initial design therefore has spacing 5, while the simplified design has spacing 50. This spacing says little about the number or order of commands required.

For a positive target $t$ we consider three policies. Negative edits give the same results by reflection when the application permits symmetric displacements.
\begin{itemize}
\item \textbf{Free.} Intermediate values may lie on either side of the start or target. A preview that checks the final edit only can support this policy.
\item \textbf{Interval.} Each $x_j$ lies in $[0,t]$. Reversals are permitted. This models a requirement to keep intermediate values within the span of the requested correction.
\item \textbf{Monotone.} Each step moves toward the target without passing it, so $0\leq x_{j-1}\leq x_j\leq t$. This models a one-direction adjustment.
\end{itemize}
The span $[0,t]$ models a design constraint. Enforcing it requires a known bound. If the exact target is already available to the application, it could simply assign that value.

\subsection{An exact test for three commands}
Let $P_3$ contain the sums of one, two or three positive magnitudes from $\M$, allowing repetition. A positive target can be reached in at most three interval-constrained adjustments exactly when it belongs to
\begin{equation}\label{eq:test}
 P_3\ \cup\ \{a-b+c:\ a,b,c\in\M,\ b\leq\min(a,c)\}.
\end{equation}
\textit{Proof.} The first step must be positive because the path starts at zero. The last must be positive because a negative last step would require a preceding value above the target. Thus only a three-step path can contain a negative step, in the middle. For $t=a-b+c$, the lower bound $a-b\geq0$ requires $b\leq a$, and the upper bound $a\leq t$ requires $b\leq c$. Conversely these two inequalities keep both intermediate values in $[0,t]$. All positive sums have a monotone realization. \hfill$\square$

With $\M=\{10,25,50\}$, the free sequence $+25,-10,-10$ reaches 5. No interval path can begin because the smallest step exceeds 5. Conversely, $20-5+20$ reaches 35 within the interval despite a reversal.

\section{Computational evaluation}
\subsection{Design space and endpoints}
The main benchmark contains $\T=\{5,10,\ldots,100\}$. Its spacing matches the initial vocabulary's unrestricted grid, and its largest target is twice the largest original label. Each target receives equal weight. This construction favors five-tick increments, so we also test other target sets. Three accepted adjustments form the primary budget because this is the smallest budget at which reversal can add an interval-feasible target. We examine budgets $B=1,\ldots,6$ to assess sensitivity.

We enumerate every nonempty subset of $\{5,10,\ldots,50\}$ with at most four elements. There are $10+45+120+210=385$ vocabularies, each with $2|\M|$ signed adjustment commands. We exclude axis poses and the stop pose from this count. Neither the sign nor the ordering of a candidate's physical finger mappings affects the numerical search. Separate runs consider every integer triple $1\leq a<b<c\leq50$.

For policy $p$, let $R_{p,B}(t,\M)$ contain endpoints reachable within $B$ commands, including zero. Define coverage $C$ and mean absolute residual $E$ by
\begin{equation}\label{eq:metrics}
 C=\frac{1}{|\T|}\sum_{t\in\T}\mathbf{1}\{t\in R_{p,B}(t,\M)\},\qquad
 E=\frac{1}{|\T|}\sum_{t\in\T}\min_{x\in R_{p,B}(t,\M)}|t-x|.
\end{equation}
$E$ is a best-case representational error in ticks. Choosing no edit is allowed when no command improves the result. We record the shortest exact path separately for each reachable target. Averaging command counts only over successful targets can make an inflexible design look efficient.

\subsection{Search and verification}
Breadth-first search starts at zero and tries both signs of every magnitude. Each transition costs one command. We discard disallowed transitions and retain the earliest visit to each state. A later visit cannot improve the remaining budget because all future choices depend only on the current state, target and policy. For a fixed target the search visits at most $2B\max(\M)+1$ integer positions. Modes add a separate state for each active resolution.

The 385 vocabularies, three policies and six budgets yield 6,930 summary rows. For all 175 vocabularies of size one to three, direct ordered enumeration independently reproduced the endpoints and minimum costs through three actions in $175\times20\times3=10{,}500$ cases. A second check used Eq.~\eqref{eq:test}, positive sums and unrestricted signed sums to reproduce all 1,155 three-action coverage counts, including the four-magnitude designs. All recorded exact paths were replayed. These are deterministic checks over a finite design space. No participant sampling or inferential statistics enter the analysis.

\subsection{Results for the two recorded designs and three alternatives}
Table~\ref{tab:main} compares the historical labels and selected counterfactual assignments. The original triple reaches 17 targets freely, 15 inside the interval and 12 monotonically. The reduced design reaches only 50 and 100. Its mean residual increases from 12.5 to 22.5 ticks when overshoot is disallowed because the nearest allowable value must then lie at or below the target.
\begin{table}[H]
\centering\small
\caption{Exact targets out of 20 and mean absolute residual in ticks at a budget of three adjustments. Each row allows both signs of each listed magnitude. Lower residual is better.}\label{tab:main}
\renewcommand{\arraystretch}{1.12}
\begin{tabular*}{\linewidth}{@{\extracolsep{\fill}}llrrrrrr@{}}
\toprule
 & & \multicolumn{2}{c}{Free} & \multicolumn{2}{c}{Interval} & \multicolumn{2}{c}{Monotone}\\
\cmidrule(lr){3-4}\cmidrule(lr){5-6}\cmidrule(l){7-8}
Design & Magnitudes & Hits & $E$ & Hits & $E$ & Hits & $E$\\\midrule
Reduced & 50 & 2&12.50&2&22.50&2&22.50\\
Original & 10, 25, 50 &17&0.75&15&1.25&12&2.25\\
Alternative & 5, 30, 50 &20&0.00&17&1.00&14&2.00\\
Alternative & 5, 20, 50 &19&0.25&19&0.25&15&1.50\\
Four magnitudes & 5, 15, 30, 50 &20&0.00&20&0.00&20&0.00\\
\bottomrule
\end{tabular*}
\end{table}
\begin{figure}[H]
\centering\includegraphics[width=\linewidth]{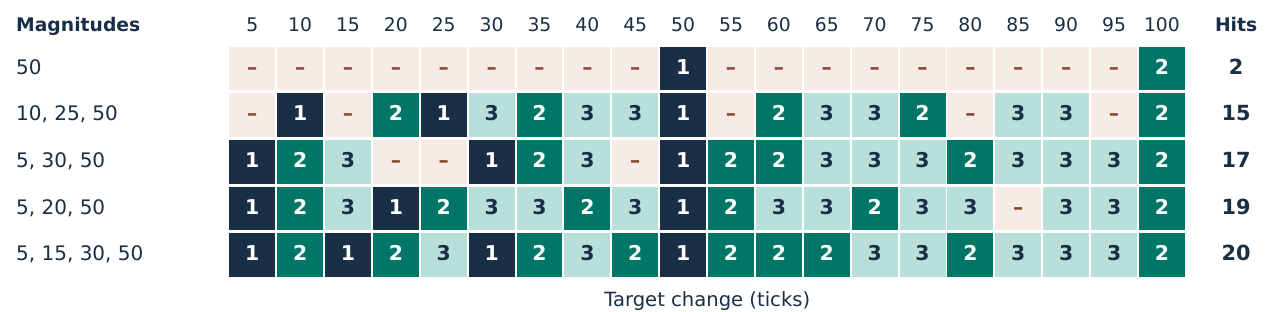}
\caption{Shortest exact paths under the interval policy. Each cell gives the minimum number of adjustments up to three. A dash means the budget is insufficient or the target is impossible. The only miss for $\{5,20,50\}$ is 85 ticks.}\label{fig:heat}
\end{figure}
Figure~\ref{fig:heat} shows the cost of changing the assignment. The original triple reaches 25 in one command and 35 in two. The interval winner needs two and three, respectively. Conversely, it reaches 5 in one command and 15 in three, while the original cannot reach either inside its interval. For 15 the only admissible first move is 10, after which only a return to zero is possible. A change in coverage can therefore hide a loss on a common individual edit.

\section{Choosing gesture increments}
\subsection{How many magnitudes suffice?}
We maximize $C$ separately for each vocabulary size and policy, retaining ties. The three policies produce different frontiers (Table~\ref{tab:best}). Three magnitudes suffice for full free coverage. On the five-tick design grid, four are necessary and sufficient for full interval or monotone coverage at this budget. The additional magnitude requires two more signed poses under direct mapping. The search imposes no requirement to retain the original 50-tick command.
\begin{table}[H]
\centering\small
\caption{Maximum number of targets reached in three commands. Parentheses give the number of maximizing vocabularies among all candidates of the indicated size.}\label{tab:best}
\begin{tabular*}{\linewidth}{@{\extracolsep{\fill}}rrrrrr@{}}
\toprule
Magnitudes & Signed poses & Candidates & Free & Interval & Monotone\\\midrule
1&2&10&3 (6)&3 (6)&3 (6)\\
2&4&45&12 (6)&10 (8)&9 (8)\\
3&6&120&20 (12)&19 (1)&16 (10)\\
4&8&210&20 (140)&20 (25)&20 (10)\\
\bottomrule
\end{tabular*}
\end{table}
Only $\{5,20,50\}$ reaches 19 targets under the interval policy among the 120 triples. To check whether the candidate grid created the result, we used Eq.~\eqref{eq:test} for all $\binom{50}{3}=19{,}600$ integer triples. The same triple remained the sole maximizer. Two triples reached 18 targets and ten reached 17. The target grid stayed fixed throughout this test. Uniqueness applies to this objective and range.

\subsection{One more command or a wider interval}
The 85-tick target requires four commands with $\{5,20,50\}$. One exact path visits $5,55,35,85$. With a four-command budget this triple covers all targets, as do 17 other triples under the interval policy. The minimum costs for $\{5,20,50\}$ sum to 49 across the 20 targets, or 2.45 adjustments per target. With $\{5,15,30,50\}$ the corresponding figure is $43/20=2.15$. These averages cover the same targets and omit gesture preparation time.

\begin{figure}[H]
\centering\includegraphics[width=\linewidth]{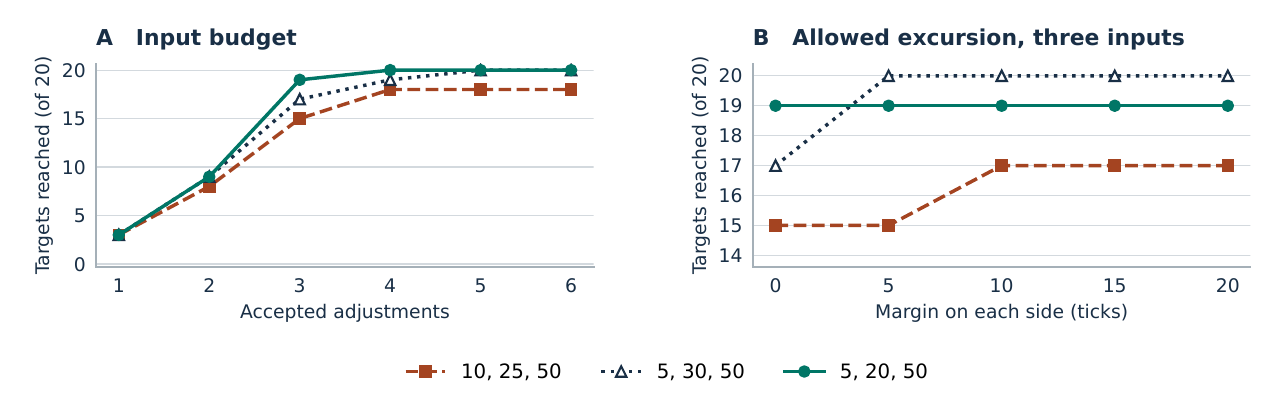}
\caption{Effects of changing the task constraints. (A) Increasing the budget with a fixed interval. (B) Widening the interval to $[-h,t+h]$ at a fixed budget of three. Vertical scales differ. Markers show the evaluated settings.}\label{fig:sensitivity}
\end{figure}
Figure~\ref{fig:sensitivity}B shows a reversal in the ranking. With just five ticks of temporary excursion, $\{5,30,50\}$ reaches all 20 targets. To reach 20 it can move through $-5,25,20$. At zero margin it would take four $+5$ steps. A preview that tolerates excursions may therefore warrant a different mapping from an editor that checks every intermediate dimension.

\subsection{Sensitivity to the task distribution}
For interval-constrained edits of 5 through 50 in steps of 5, 15 triples cover all ten targets. For 5 through 150, $\{5,20,50\}$ and $\{35,40,50\}$ tie at 22 of 30. The first achieves a mean residual of 3.17 ticks, while $\{5,30,50\}$ reaches only 21 but lowers the residual to 2.67. Selection depends on whether exact hits or the size of missed corrections matters more.

For integer targets 1 through 100, the best five-tick-grid triple reaches only 19 of 100 under the interval rule. Any sum of its commands remains divisible by five, excluding 80 targets in advance. Frequent off-grid edits call for finer steps or numeric entry. For the four targets 25, 50, 75 and 100, both the original triple and $\{5,20,50\}$ reach all four. Equal weighting of the main 20 targets is a benchmark choice, and the coverage fractions cannot be read as field success rates.

\subsection{Resolution switching}
A pair of sign gestures can serve two resolutions if a separate action toggles between them. We compared each of the 45 magnitude pairs with direct access to both signs of both magnitudes. The toggle model starts each target at the larger step, charges one action per switch, and permits either final mode. With 5 and 50, direct access reaches 8 of 20 interval targets within three actions. A toggle reaches 5. For example, $+50,+5,+5$ reaches 60 directly, whereas switching after the first adjustment requires a fourth action. Persistent modes, automatic switching or a different initial scale would change these costs.

\section{Cognitive and ergonomic implications}
The numerical analysis assumes that every planned command is available and correctly recognized. Its most useful prediction for a user study concerns \emph{reversal}. For $\{5,20,50\}$, the four interval targets gained over monotone entry are 35, 65, 80 and 95. All require a negative middle step in a three-action solution. A person who expects every gesture to close the distance to the target may overlook all four paths. A preview could show intermediate values and offer the next signed step. Whether a hint saves time or distracts the user is an empirical question.

The original division of labor resembles Guiard's account of asymmetric bimanual action, in which one hand provides a frame of reference for the other \cite{guiard1987}. V2B uses this principle symbolically. The axis hand holds the context while the magnitude hand issues a change. A useful implementation would allow hand reversal, an axis lock for one-handed use and redundant axis labels alongside color. Axis labels are particularly important when the local frame of a rotated beam differs from the world frame.

A six-pose mapping can be difficult to recall even if it covers more targets. Gesture elicitation studies provide a way to examine whether users anticipate the assigned signs and magnitudes \cite{wobbrock2009}. Holding the axis hand in view also imposes effort. Mid-air fatigue measures \cite{hincapie2014} could reveal costs that counting adjustment events misses. Action counts alone cannot predict elapsed time, strain or recognition probability.

\section{Applications in architectural and industrial review}
\subsection{Dimensional edits with a fixed reference}
Consider a building information model (BIM) with horizontal $X,Y$ axes and vertical $Z$. The beam's local span is aligned with $X$. The user first selects a parameter and an anchor, such as the fixed end of a beam or a floor datum. For Table~\ref{tab:gesture_scenarios}, each accepted thumb or little-finger gesture requests $\pm50$~mm, with $r=1$~mm per tick and $m=50$. Each repeated gesture includes a release. The examples use the reduced vocabulary in Figure~\ref{fig:legend} and illustrative dimensions.
\begin{table}[H]
\centering\small
\caption{Six hypothetical edits using the reduced vocabulary. The left hand selects the axis. The right hand repeats a signed step. The final column gives the initial and requested dimensions.}
\label{tab:gesture_scenarios}
\renewcommand{\arraystretch}{1.2}
\begin{tabularx}{\linewidth}{@{}>{\raggedright\arraybackslash}p{0.26\linewidth}>{\raggedright\arraybackslash}p{0.22\linewidth}>{\raggedright\arraybackslash}p{0.22\linewidth}>{\raggedright\arraybackslash}X@{}}
\toprule
Selected parameter & Left hand & Right hand & Dimension \\ \midrule
Extend an H-section beam along its span & \textcolor{red!75!black}{\textbf{$X$}}: thumb & Thumb ($+50$ mm) $\times 3$ & $4000 \to 4150$ mm\\
Shorten a wall along its length & \textcolor{red!75!black}{\textbf{$X$}}: thumb & Little finger ($-50$ mm) $\times 2$ & $6000 \to 5900$ mm\\
Increase room width & \textcolor{green!45!black}{\textbf{$Y$}}: thumb + index & Thumb ($+50$ mm) $\times 2$ & $4000 \to 4100$ mm\\
Narrow a duct across its width & \textcolor{green!45!black}{\textbf{$Y$}}: thumb + index & Little finger ($-50$ mm) $\times 1$ & $600 \to 550$ mm\\
Raise a building's floor-to-floor height & \textcolor{blue!75!black}{\textbf{$Z$}}: thumb + index + middle & Thumb ($+50$ mm) $\times 4$ & $3200 \to 3400$ mm\\
Reduce a modeled column height & \textcolor{blue!75!black}{\textbf{$Z$}}: thumb + index + middle & Little finger ($-50$ mm) $\times 2$ & $3000 \to 2900$ mm\\
\bottomrule
\end{tabularx}
\end{table}

The example magnitudes are 150, 100, 100, 50, 200 and 100~mm. After reflecting negative edits, all three highlighted triples and the reduced pair of signs reach five of the six within three inputs. The 200~mm change requires four because the largest step is 50~mm. In this deliberately coarse workload, adding poses buys no extra three-command coverage. The largest gain in the main benchmark concerns smaller offsets that these scenarios omit.

\subsection{Integration and unit checks}
A CAD integration would bind a command to an object identifier, parameter, anchor, coordinate frame and unit. Extending the beam should change its span while preserving its section. Raising a floor can move constrained elements, so a BIM editor should preview dependent changes and support rollback. In automotive review, a designer could similarly propose a clearance change during a virtual inspection. In manufacturing, a reviewer could annotate a fixture discrepancy for later approval. Relevant deployment measures include incorrect parameter edits, unit conversion failures, handoff time and rework.

We tested Eq.~\eqref{eq:update} with rational arithmetic using initial dimensions $(4000,600,3200)$~mm, $r=0.1$ display units per tick, three axes, both signs, all ten grid magnitudes, and millimeters, centimeters and inches. In all 180 cases the two independent off-axis entries remained fixed, the change converted back exactly and its inverse restored the initial dimension. These checks cover the reference arithmetic. They cannot detect errors in a CAD kernel, hand tracking or physical registration.

\section{Discussion and future work}
\subsection{Commercial eyewear and input channels}
Commercial developments since 2016 offer several ways to issue discrete commands. Apple describes gaze and hand interaction for visionOS \cite{apple}, and Google describes gaze and gesture input on Galaxy XR \cite{google2025}. Other devices differ in display and sensing capabilities. Meta introduced Orion as an optical AR prototype in 2024 \cite{meta2024}. Google announced XREAL AURA wired XR glasses in October 2026 \cite{google2026}.

Meta and EssilorLuxottica introduced Ray-Ban Stories in September 2021 and Ray-Ban Meta glasses in September 2023 \cite{meta2021,meta2023}. In September 2025, Meta Ray-Ban Display paired an in-lens display with a wristband that senses muscle activity \cite{meta2025}. Samsung and Google previewed eyewear designed with Gentle Monster and Warby Parker in May 2026 \cite{samsungpreview2026,googleio2026}. Samsung announced December 10 availability in South Korea and the United States and confirmed the US release \cite{samsung2026,samsungus2026}. The roughly two-year gaps between Meta product announcements and the roughly seven months from Samsung's preview to retail describe different public milestones. They cannot establish relative development speed.

For V2B, the practical question is which events an application can read. A camera or wristband may support a discrete event without exposing individual finger joints. Audio glasses could relay a request to a CAD display. Editing an object overlaid on physical equipment would need a registered display, an appropriate tracking interface and independent checks on fit. We have not implemented or tested these paths on current glasses.

\subsection{Limits of the benchmark and proposed user study}
The optimization assumes a fixed axis, correct recognition, equal action costs and knowledge of the shortest path. It ignores occlusion, repetitions, undo and coordination. A real hand may lack enough distinguishable poses. The recordings also leave the timing of held poses and handling of intermediate states unresolved. These limits prevent inferences about the speed or accuracy of the original prototype.

A within-participant comparison could hold the device, selection method and feedback constant while varying the original triple, $\{5,20,50\}$, $\{5,30,50\}$, a two-resolution toggle, continuous adjustment with snapping and direct numeric entry. Counterbalance the conditions and stratify targets by the need for a reversal. Include off-grid targets, changes of reference frame and a delayed recall test. Compare final stored error, completion time and exact completion without numeric fallback. Record wrong-axis events, duplicate commands, fatigue and fallback use separately.

With $\{5,20,50\}$, avoiding reversals precludes four targets in three interval-constrained steps. Event logs could test how often users find these paths and how the preceding edit's final resolution affects the next mode choice.

\section{Conclusion}
The path allowed during an edit determines which signed gestures are useful. Of the 120 three-magnitude mappings on the main grid, 12 cover every target in three commands with unrestricted intermediate values. None does so inside the start-to-target interval. The best interval mapping, $\{5,20,50\}$, reaches 19 of 20, and a fourth action closes the remaining gap. On the six coarse architectural examples, the two-sign design matches the three-magnitude alternatives within the same budget. A designer can use these comparisons to choose candidate step sizes for a specified workload and then test whether people can recognize, remember and execute the required paths.

\paragraph{Acknowledgments.}
The original concept, interaction design, and prototype of V2B were developed by the author in 2016 during his graduate studies at the Interactive Telecommunications Program (ITP), New York University. Recent advances in XR motivated the author to revisit and extend this work. ChatGPT was used as an assistive tool in manuscript preparation and computational analysis.

\end{document}